\documentclass[aps,prl,twocolumn,nofootinbib,floatfix,superscriptaddress ]{revtex4-2}

\usepackage{graphicx}% Include figure files
\usepackage{dcolumn}% Align table columns on decimal point
\usepackage{bm}% bold math
\usepackage[english]{babel}

\usepackage{multirow}
\usepackage{amssymb}
\usepackage{amsmath,bbm}
\usepackage[figuresright]{rotating}
\usepackage{capt-of}
\usepackage{xcolor}
\usepackage{booktabs}
\usepackage{siunitx}
\usepackage{placeins}
\usepackage{physics}
\usepackage[hidelinks]{hyperref}

\usepackage[english]{babel}
\usepackage[autolanguage]{numprint}

\begin{document}
\title{Precision Projection Quantum Monte Carlo for Finite Molecules\\ and Low-Dimensional Materials}

\author{Fabian Hildenbrand}
\email{f.hildenbrand@fz-juelich.de}
\affiliation{Institute for Advanced Simulation (IAS-4) and Cluster of Excellence ``Color meets Flavor'', Forschungszentrum J\"{u}lich, D-52425 J\"{u}lich, Germany}
%\affiliation{Helmholtz-Institut f\"{u}r Strahlen- und Kernphysik, Bethe Center for Theoretical Physics\\
%and Cluster of Excellence ``Color meets Flavor'', Universit\"{a}t Bonn, D-53115 Bonn, Germany}
\author{Thomas C. Luu}
\email{t.luu@fz-juelich.de}
\affiliation{Institute for Advanced Simulation (IAS-4) and Cluster of Excellence ``Color meets Flavor'', Forschungszentrum J\"{u}lich, D-52425 J\"{u}lich, Germany}
%\affiliation{Helmholtz-Institut f\"{u}r Strahlen- und Kernphysik, Bethe Center for Theoretical Physics\\
%and Cluster of Excellence ``Color meets Flavor'', Universit\"{a}t Bonn, D-53115 Bonn, Germany}

\author{Ulf-G.~Mei{\ss}ner}
\email{meissner@hiskp.uni-bonn.de}
\affiliation{Helmholtz-Institut f\"{u}r Strahlen- und Kernphysik, Bethe Center for Theoretical Physics\\
and Cluster of Excellence ``Color meets Flavor'', Universit\"{a}t Bonn, D-53115 Bonn, Germany}
%\affiliation{Institute for Advanced Simulation (IAS-4), Forschungszentrum J\"{u}lich, D-52425 J\"{u}lich, Germany}
% %\affiliation{Peng Huanwu Collaborative Center for Research and Education, International Institute for Interdisciplinary and Frontiers, Beihang %University, Beijing 100191, China}

\date{\today}

\begin{abstract}
We present the application of zero temperature micro-canonical Quantum Monte Carlo, also known as projection Quantum Monte Carlo (pQMC), to low-dimensional condensed matter systems. pQMC, such as used in Nuclear Lattice Effective Field Theory, has been applied to nuclear and hadronic physics with great success. Here we build upon the advances, in particular in the treatment of exited states and apply pQMC to selected condensed matter systems: perylene,C$_{20}$, C$_{40}$, C$_{60}$, and the $(7,5)$ carbon nanotube. These examples capture both bipartite and non-bipartite geometries, and we consider both Hubbard onsite and screened Coulomb interactions, as well as non-zero chemical potential $\mu$. We demonstrate how pQMC has a much reduced sign problem compared to grand canonical, or determinant, Quantum Monte Carlo for many observables of interest. As simulations are performed at zero temperature, pQMC eliminates the need for any zero-temperature extrapolation and its associated systematic error.
\end{abstract}

%%%%%%%%%%%%%%%%%%%%%%%%%%%%%%%%%%%%

\maketitle

\section{Introduction}
Projection Quantum Monte Carlo (pQMC) is a workhorse of nuclear \emph{ab initio} theory. Performed within a micro-canonical fixed $N$-body Hilbert space, pQMC has been successfully applied to a large variety of problems in nuclear physics. Within the framework of Nuclear Lattice Effective Field Theory (NLEFT), upon which this work is based, applications range from nuclear matter at saturation density, to the structure of light to medium mass nuclei~\cite{Elhatisari:2022zrb}, and more recently to first applications in the heavy mass region~\cite{Hildenbrand:2025voq,Hildenbrand:2026iht,Niu:2025uxk} and hypernuclei~\cite{Hildenbrand:2024ypw}. Other methods, such as variational, Green's function and Auxiliary Field Diffusion MC, also employ pQMC regularly, e.g.~see Ref.~\cite{Carlson:2014vla} for an early review as well as~\cite{Curry:2025pna} for a recent update. In condensed matter physics pQMC has been used to calculate properties of e.g.~C$_{60}$ in the 1990s~\cite{PhysRevB.54.1692,PhysRevB.56.6542} and also polyacene~\cite{PhysRevB.57.8927} as well as at the beginning of the century~\cite{10.1063/5.0302374}. More recently it was used to investigate the ground state transitions of certain 2D systems~\cite{PhysRevB.90.085146,Wang:2017ohn} and to understand the properties of graphene flakes~\cite{PhysRevB.81.115416,PhysRevLett.106.226401,PhysRevB.96.115155}. However, grand-canonical (GC), or determinant, QMC (dQMC) simulations that utilize a thermal bath within the full Fock space are typically the norm, see e.g.~\cite{Meng:2010cay,Smith:2014tha,Buividovich:2018yar,Rodekamp:2024ixu,Ostmeyer:2020uov,Smith:2014tha,Ostmeyer:2021efs,Luu:2015gpl,PhysRevB.111.155118}. If systems are small enough, the density-matrix renormalization group (DMRG)~\cite{Schollwock2011,SciPostPhysCore.9.1.003,PhysRevB.93.165406} is also readily used.

A limitation all QMC simulations encounter is the sign problem~\cite{Troyer:2004ge}. This occurs e.g.~if excited states are close to their ground~state, causing the system to be `frustrated'.  This incurs a sign problem that prevents discrete multiplets from being sufficiently resolved. The early calculations of C$_{60}$ suffered exactly from this, and this lead to inconsistent claims about its ground state~\cite{SciPostPhysCore.9.1.003} and the applicability of Hund's rule for fullerenes~\cite{10.1063/5.0302374} in general. In GC simulations the near degeneracies between neighboring Hilbert sectors, or charge sectors, will also lead to a frustrated system that suffers from a sign problem. This occurs e.g. when simulations are performed with a non-zero chemical potential. This remains an active field of research in dQMC where methods such as contour deformation~\cite{Alexandru:2015xva,Gantgen:2023byf} and machine learning techniques~\cite{Alexandru:2017czx,Wynen:2020uzx,Rodekamp:2022xpf,Schuh:2025gks,Schuh:2026dvp,Kreit:2026ayc} have been applied to alleviate the sign problem.  

Near degeneracies occur readily in nuclear systems as well, and powerful methods have been developed to tackle the problems that result from these situations. In this Letter we demonstrate how techniques developed within the lattice QCD and NLEFT communities can overcome this problem and apply it in the context of condensed matter and solid-state physics. In particular, we apply multi-channel simulations analyzed within the generalized eigenvector problem (GEVP) framework to correctly calculate the ground state of C$_{60}$, resolving the question of its ground state ordering. This formalism works equally well for excited multi-body states, and we provide high precision calculations of excited states and other observables, and for a range of systems starting from small systems such as perylene and $C_{20}$ over to medium sized systems such as $C_{40}$ and $C_{60}$ to scaling systems such as a (7,5) nanotube.
Just as important, we show that the general sign problem is greatly alleviated in pQMC, when compared to dQMC, for many observables of interest. Our findings show that pQMC is a viable and competitive alternative to dQMC, and in many cases where the sign problem is involved, can be superior.

\vfill

\section{Methodology}
We present here a cross field method application for which we ported
and developed our code based on NLEFT which is designed to solve nuclear problems with $A$ particles in cubic boxes of size $L^3$ to be applicable for 2D systems with $N$ particles and $n_s$ lattice sites. Thus, we use tools developed for solving nuclear problems to address problems in condensed matter. The general working principles of NLEFT are explained in great detail in Refs.~\cite{Lahde:2019npb,Lee:2025req} and are up to minor differences similar to the pQMC methods used in condensed matter and solid state physics. 
We therefore focus here on the core ingredients of this method and on adaptions and methodical changes compared to common GC calculations done in Lattice QCD as well as solid state simulations and the way we address excited states. NLEFT applies pQMC in the canonical scheme, i.e. a fixed number of particles at $T=0$. We start from the GC partition function:
\begin{equation}
  \mathcal{Z}_{dQMC}=\Tr{e^{-\beta H}}\,
\end{equation}
where $\beta$ is the inverse temperature and $H$ the Hamiltonian. We use canonical units with $\hbar=c=k_B=1$ throughout. 

We work directly in the canonical framework and therefore project onto the $N$-body subspace of the full Fock space:
\begin{subequations}
\begin{align}
  \mathcal{Z}_{C}=&\Tr_N{e^{-\beta H}}=\Tr{\mathcal{P}_Ne^{-\beta H}}\,,\\
  \mathcal{P}_N=&\frac{1}{2\pi}\int\dd{\phi}e^{-i\phi(\hat{N}-N)}\,.
\end{align}
\end{subequations}
Since $[H,\hat{N}]=0$ the projector $\mathcal{P}_N$ commutes on every time slice with time evolution operator. In a second step we replace the trace with a one Slater determinant trial state $\ket{\Psi_t}$, which we evolve in Euclidean time $\tau$,
\begin{equation}
  \ket{\Psi(\tau')}=\exp(-H\tau')\ket{\Psi_t}\ .
\end{equation}
The corresponding partition function $\mathcal{Z}(\tau)$ reads
\begin{equation}
  \mathcal{Z}(\tau)= \bra{\Psi(\tau')}\exp(-H\tau)\ket{\Psi(\tau')}\,
\end{equation}
which allows us to extract in the limit of $\tau\to\infty$ the expectation value of any normal ordered operator $\mathcal{O}$ of the energetic lowest-lying state $\ket{\Psi_0}$, where we enter $H$ at mid-time:
\begin{equation}
  \expval{\mathcal{O}}{\Psi_0}=\lim_{\tau\rightarrow\infty}\frac{\expval{e^{-H{\tau}/{2}}\mathcal{O}e^{-{H\tau}/{2}}}{\Psi(\tau')}}{\bra{\Psi(\tau')}\exp(-H\tau)\ket{\Psi(\tau')}}\,.\label{eq:meas}
\end{equation}
For the simulation we use the established shuttle algorithm of NLEFT~\cite{Lu:2018bat}. 

\begin{figure}[t]
  \centering
  \includegraphics[width=\linewidth]{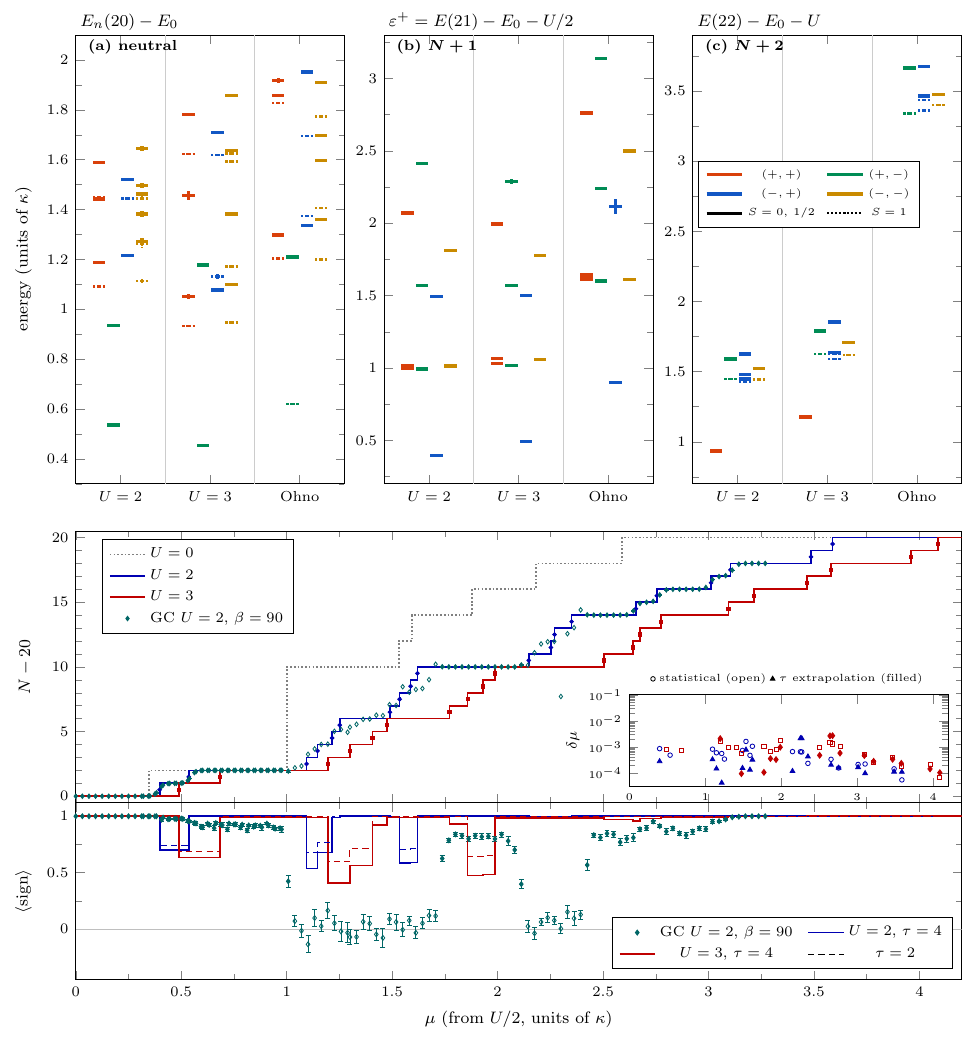}
  \caption{Results for perylene. The top panels a, b, c show the neutral,one and two particle addition spectrum, respectively, for the Hubbard model with $U=2, 3$ as well as the Ohno model. The color of the lines designate their symmetry under parity and charge conjugation, ($P,C$).  The corresponding data are listed in Table~\ref{tab:perylene-spec}.
  The two bottom panels show calculations for the Hubbard Model at $U=2,3$ for the charge as well as a comparison with a dQMC calculation at $U=2$. In addition we show the accompanying average phase, the uncertainty for our simulations are here of the order $10^{-4}$ and covered by the symbol size. The phase drops around $\mu\approx0.5$ because of the simultaneous calculation of excited states and not the ground-state.
  The insets show the error on the charge step size.}
  \label{fig:Perylene}
\end{figure}

What differentiates our work from previous pQMC condensed matter simulations is the adaptation of the multi-channel formulation. This enables a simultaneous sampling of $n_{\rm ch}$ multiple states that lie in the same symmetry group by using symmetry-adapted Slater-determinant channels and solving its resultant GEVP, as is commonly done in lattice QCD~\cite{Luscher:1990ck}. For this we propagate every single channel Slater determinant $\ket{\Psi_c}$ and the corresponding symmetry image with the same auxiliary field and sample with respect of the sum of absolute values of all overlaps. Hence we obtain the corresponding norm $\mathcal{N}$ and Hamiltonian $H$ matrices in channel space:
\begin{subequations}
\begin{align}
  \mathcal{N}_{lc}&=\expval{\frac{\sum_g \chi(g)\mathcal{Z}_{l(c,g)}}{\sum_{l(c,g)}\abs{\mathcal{Z}_{l(c,g)}}}}~,\\
H_{lc} &= \expval{\frac{\sum_g \chi(g)\,\mel{L_l}{H}{R_{(c,g)}}}{\sum_{l(c,g)}\abs{\mathcal{Z}_{l(c,g)}}}}~,\,
\end{align}
\end{subequations}
where $\chi$ is the corresponding projection of the symmetry groups~\cite{Dresselhaus2008GroupTheory}, $\bra{L}$ and $\ket{R}$ are left- and right-propagated channel trial states of Eq.\eqref{eq:meas}, 
respectively, with the corresponding channel indices $l,c$ and the group element $g$. We then solve the corresponding eigenvalue problem $H v = E\mathcal{N}v$ and obtain the lowest eigenstates $E_i(\tau)=E_i+\mathcal{O}(\exp(-\Delta E \tau))$. This allows us to solve directly for discrete multiplets. This method is highly efficient in separating states that have the same quantum numbers. It was pioneered in NLEFT to enable the first calculation of the Hoyle state in $^{12}$C from \emph{ab-initio theory}~\cite{Lee:2008fa,Epelbaum:2011md}, as the ground state and excited state of $^{12}$C share the same $J^P=0^+$ quantum numbers. We use exactly this feature in this work to be able to disentangle such states e.g. in the calculation of perylene to split the eight states living in the same irreducible representation in the neutral spectrum. However, it also allows us to easily split states of different symmetries, which we will use to get precise level orderings in carbon fullerenes. Modern phase-less AFQMC applications, for example in Quantum Chemistry, struggle from such exited states~\cite{10.1063/5.0302374} and early applications of pQMC could not remove the contamination of the first exited state completely~\cite{PhysRevB.71.165436}. Our approach resolves such issues. Symmetry projection are also used in constrained path MC to obtained the lowest eigenstate~\cite{PhysRevB.88.125132,shee2019singlet}. A second way to obtain excitation energies via correlators, similar to GC calculations, is described in the End Matter.

\begin{figure}[t]
  \centering
  \includegraphics[width=\linewidth]{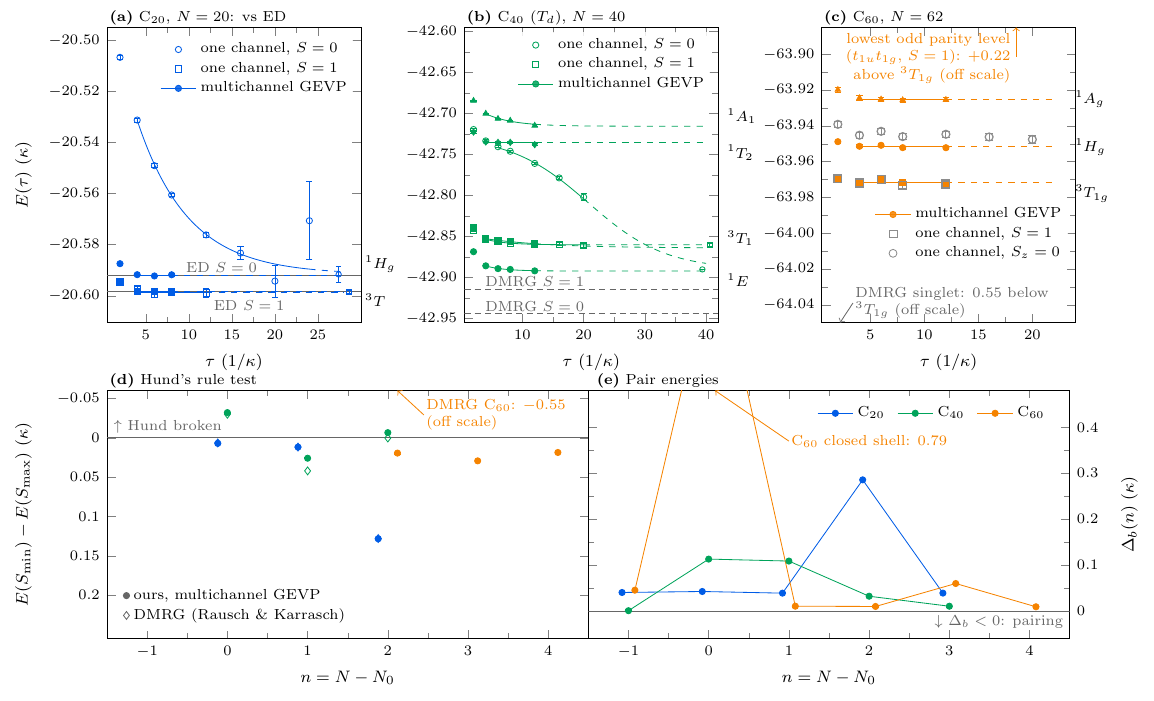}
  \caption{GEVP and single channel results for a) $C_{20}$ b) $C_{40}$ and c) $C_{60}$ for selected states compared to ED and DMRG results as function of Euclidean time $\tau$ and classified by their point group irrep~\cite{Dresselhaus2008GroupTheory}. In panel d) we show the test of Hund's rule for a wider range of sectors, with the corresponding pair energy $\Delta_b$ given in panel e).}
  \label{fig:fullerenes}
\end{figure}

The main advantage of pQMC over dQMC simulations is that it keeps the particle number fixed, hence energy levels close to each other but different in particle number do not influence each other and hence do not create a sign problem for such structures. In addition the chemical potential is only a constant energy shift. This is in particular useful for calculations of e.g.~the charge of 2D materials. In addition we calculate absolute energies and not energy difference with respect to the ground-state, hence also the energy of the ground-state is directly accessible, which may be useful for finite molecules. In addition the simulations are directly performed at $T=0$, hence no extrapolation to zero-temperature is needed, as is required in dQMC.

In this work we consider two models, the Hubbard model and a screened Coulomb model, the PPP~\cite{Pariser1953_I,Pariser1953_II,Pople1953} in the Ohno parametrization~\cite{Ohno1964}. Our Hamiltonian reads up to a constant:
\begin{equation}
  H = \sum_{x,y,\sigma}K_{xy}c^{\dagger}_{x\sigma}c_{y\sigma} + \frac{1}{2}\sum_{x,y} q_xV_{xy}q_y-\sum_x\mu_xn_x\ ,
\end{equation}
with $q_x=n_x-1$ and $n_x=n_{x\uparrow}+n_{x\downarrow}$.
The connectivity matrix $K_{xy}=-\kappa_{xy}$ depends on the system's geometry and defines its kinematics: $\kappa_{xy}=\kappa$ for nearest neighbours and zero otherwise. We assume a homogeneous chemical potential $\mu_x=\mu\ \forall\ x$. Since we are working canonically $\sum_{x} n_x = N$, so $\mu N$ is fixed and one calculation at $\mu=0$ covers all possible chemical potentials. For the Hubbard model we have $V_{xy}=U\delta_{xy}$ and for the PPP model in the Ohno
parametrization~\cite{Ohno1964} we have
\begin{equation}
  V_{xy} = \frac{U}{\sqrt{1+\left(r_{xy}/r_0\right)^2}}\,,
  \qquad r_0 = \frac{\alpha}{\varepsilon\,U}\,,
\end{equation}
where $V_{xx}=U$, $\alpha \simeq 1/137$ is the fine-structure constant and $\varepsilon$ the dielectric constant. Note that $V_{xy}\to \alpha/(\varepsilon\, r_{xy})$ at large distances. We choose $U=10/3\,\kappa$, $\kappa = 2.4$~eV, $\varepsilon=2$ and a bond length $d=1.4$~\AA. These parameters reproduce
the experimental values for $S_1$ and $T_1$ for perylene, see e.g. Ref.~\cite{clarke1969location,Birks1961}.

Temporal discretization effects depend on the observable. Using $\mathcal{O}=H$ in~\eqref{eq:meas} gives the ground state energy and has errors that scale as $\mathcal{O}(a_t^4)$. Correlator effective energies as well as one-particle gaps scale with $\mathcal{O}(a_t^2)$  
similar to the errors of dQMC simulations. See the End~Matter for details. 

Our pQMC code scales in complexity as $\mathcal{O}(n_s^2\times N\times N_t)$ which is similar to the $\mathcal{O}(n_s^3\times N_t)$ of dQMC simulations at half filling $N=n_s$~\cite{Luu:2026klp}. It, however, profits from the reduced projection time $N_t$ needed. Multiple channels scale additionally like $n_{\rm ch}^{1.7}$ in the worst case.

\section{Results and discussion}
We present results obtained over a wide range of problems with different lattice geometries as well as system sizes, considering a small bipartite system with open boundary conditions, perylene, as well as non-bipartite systems like the $C_{20}$, $C_{40}$ and $C_{60}$ fullerenes.  We also consider a larger single cell (7,5) carbon nanotube with 436 lattice sites, where we apply periodic boundary conditions on the ends of the cell.

Figure~\ref{fig:Perylene} shows our results for perylene. We present here the full neutral, one and two particle addition spectrum for a bipartite lattice calculated in our multichannel approach. In addition we show the charge and average phase as function of $\mu$ and also present a comparison to results achieved at finite temperature for the same observable, We are able to resolve each charge step with at least $\Delta\mu\leq 10^{-2}$. The inset for the charge shows the corresponding step errors. The bottom panel displays the average phase for the Hubbard model for selected $\tau$. In addition we show the charge as well as the average phase for comparison of a GC calculation performed in Ref.~\cite{Sinilkov:2026uiv}, where we find agreement with the ground-state charge up to thermal fluctuations. Our calculation can resolve each individual step to high precision. Perylene was also discussed intensively in Ref.~\cite{Rodekamp:2024ixu}, the difference from our results to theirs are mainly attributed to their high temperature.
Of particular interest is the large particle addition region (adding $10-14$ particles), corresponding to large $\mu$, where the dQMC simulations have a sign problem, while for our pQMC simulations it is suppressed. The reason for this is that here energy levels of neighbouring particle numbers are degenerate, or nearly so, and therefore dQMC simulations struggle to resolve them. In contrast, pQMC removes such degenerate levels and hence requires a shorter projection time. Another illustration of this is given for a toy 4-site ring problem in the End Matter.

We also study Carbon fullerenes at $U=2$ and revisit the question of the applicability of Hund's rule. Therefore, we compute the states in question for $C_{20}$ as a benchmark against the DMRG calculation~\cite{SciPostPhysCore.9.1.003} and their exact diagonalisation (ED).  We also consider $C_{40}$ and perform a full analysis of $C_{60}$. Our results regarding Hund's rule are shown in Fig.~\ref{fig:fullerenes}. Here we clearly highlight again the strength of our GEVP approach: while the single channel calculations are not fully converged at $\tau\sim20$ the GEVP results are clearly flat at $\tau\sim4$. We agree with the ED for $C_{20}$ and our uncertainties are at the $10^{-4}$ level for both $C_{40}$ and $C_{60}$. While we can confirm the breaking of Hund's rule for $C_{40}$ as our splitting is similar to the DMRG results, our absolute energy differs from the DMRG result. In particular the level ordering is fixed here by the GEVP immediately. The single channel calculation can be improved in this case by a better trial wave. In contrast our calculations rules out the breaking of Hund's rule for $C_{60}$ and resolves the level ordering here by high precision. In addition we show the corresponding test of Hund's rule for selected states and the corresponding pair energies $\Delta_b$ for these fullerenes and show clearly that there is no pair binding for $C_{60}$ in the Hubbard model at $U=2$. The results by Ref.~\cite{PhysRevB.93.165406} for a different model show also a breaking of Hund's rule for $C_{60}$, this, however, does not contradict our results.

In Fig.~\ref{fig:$C_{60}$} we show results for the pair addition to orbitals $31-33$ and $34-36$ as well as the corresponding removals to orbitals $26-30$ and $17-25$ up to a precision of $\sim 10^{-4}$. In addition we show the ground-state charge as a function of the chemical potential together with the corresponding average phase. In comparison to other methods like for example normalising flow \cite{Kreit:2026ayc} we are able to resolve the actual steps of the full staircase, a crude estimate for a dQMC calculation based on our result is that at most a step can be resolved once $\beta=6/(\Delta\mu)\approx 600-3000$ for a median step width $\Delta\mu$. Note that our panel for the average phase shows far more dips compared to the results in Ref.~\cite{Kreit:2026ayc}, however, the chosen resolution in $\mu$ in their work is far to coarse to resolve every problematic sector. 

\begin{figure}[t]
 \centering
 \includegraphics[width=\linewidth]{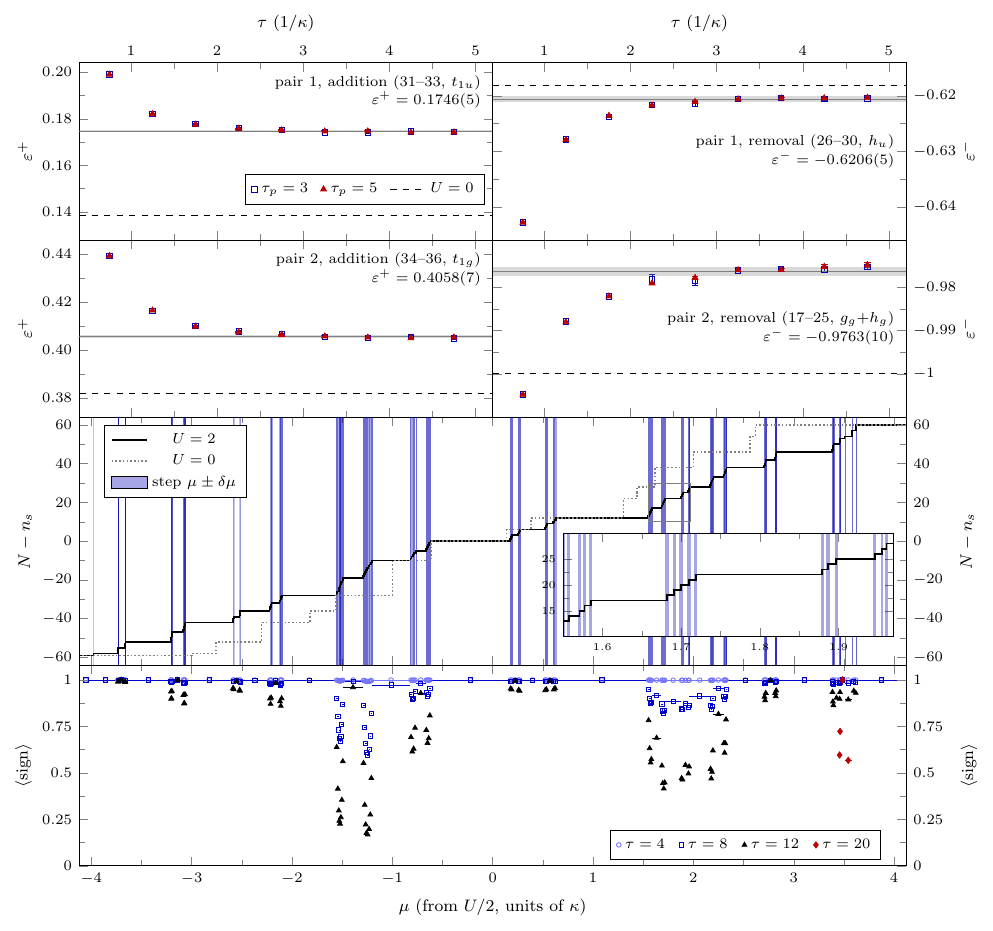}
 \caption{Results for $C_{60}$ in the Hubbard model at $U=2$. We show the addition/removal energy of the first 2 pairs in the 2x2 panel. The panel below shows the charge of the ground-state as the function of $\mu$, the blue bands represents the uncertainties. The inset of this figure shows a zoom showing that we can actually resolve every single electron addition ($N=117-120$ are degenerate, $N=115,116$ are skipped, checked with ED). The bottom panel shows the average phase for corresponding ground-state particle number for the used $\tau$, if no large $\tau$ are available the results are converged before. }
 \label{fig:$C_{60}$}
\end{figure}

\begin{figure}[t]
 \centering
 \includegraphics[width=\linewidth]{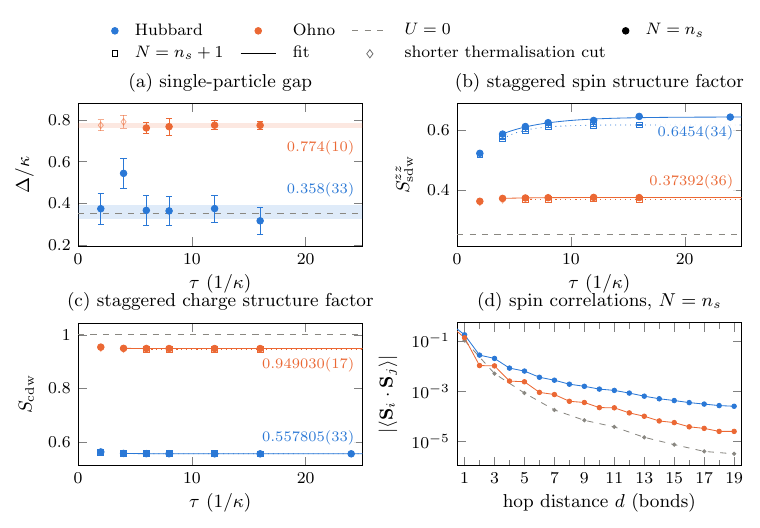}
 \caption{For one unit cell of a (7,5) carbon nano-tube we show a) single particle gap, b) the staggered spin structure factor, c) the staggered charge structure factor all as function of as function of Euclidean time and d) the spin correlations as a function of the hopping distance $d$. We show this results for the Hubbard as well as the Ohno model.}
 \label{fig:cnt}
\end{figure}

In Fig.~\ref{fig:cnt} we show calculations for the one unit cell (7,5) nanotube using both the Hubbard model at $U=10/3\kappa$ and PPP interaction with parameters given earlier.  We provide results for the single-particle gap, and as an example of other non-trivial observables,  we calculate structure factors and spin correlations for both interactions. Expressions for these observables are given in the End Matter.  As expected, the charge density wave (csw) is more prominent with extended interactions compared to the Hubbard interaction, while the opposite occurs for the spin density wave (sdw)~\cite{PhysRevLett.53.2327}. For practical purposes we choose $a_t=0.1$. Although most observables converge quickly in Euclidean time, the Hubbard model has a longer convergence time for the staggered spin structure factor compared to the PPP since it has to build strong spin correlations at low-energy excitations. In particular this also shows that this precision MC method scales to regions where DMRG for example struggles.

\section{Summary and outlook}
The sign problem has historically hindered pQMC simulations in condensed matter systems, often preventing the correct identification and ordering of ground and excited states. Within dQMC, simulations are thus performed at unphysically large temperatures. %, are small $\beta$. 
By incorporating techniques developed in LQCD and NLEFT simulations, we show how pQMC simulations of low-dimensional condensed matter systems can now properly resolve ground and excited states at unprecedented precision, providing essentially zero temperature, $\beta\to\infty$ results. We demonstrate the efficacy of pQMC for selected low-dimensional systems, resolving an old level-ordering problem in C$_{60}$ and demonstrating superior sign problem performance compared to recent results. Though the scaling of pQMC is identical to dQMC, its real advantage comes from its elimination of any finite temperature systematics and its greatly alleviated sign problem. 

\vfill
\FloatBarrier
\section{Acknowledgements} We thank P.~Sinilkov for providing us the dQMC data for perylene. 
This work was supported in part by the European
Research Council (ERC) under the European Union's Horizon 2020 research
and innovation programme (grant agreement No.~101018170),
 by the CAS President's International Fellowship Initiative (PIFI) (Grant No.~2025PD0022), and by the Deutsche Forschungsgemeinschaft (DFG, German Research Foundation) as part of the CRC 1639 NuMeriQS–project no.~511713970. 
The authors thank the Gauss Centre for Supercomputing e.V. (GCS) for providing computing time on the Supercomputer JUPITER at the Jülich Supercomputing Centre via the John von Neumann Institute for Computing. JUPITER is supported by the EuroHPC JU and GCS through funding by the European Commission, the German Federal Ministry of Research, Technology and Space, and the Ministry of Culture and Science of the State of North Rhine-Westphalia.
We also thank the Jülich Supercomputing Centre for providing dedicated HPC time on the \mbox{JURECA DC} GPU partition for the \mbox{EXOTIC} project, as well as the computing time granted by the JARA Vergabegremium and provided on the JARA Partition part of the supercomputer JURECA at Forschungszentrum Jülich~\cite{jureca-2021}.
Claude AI was used to generate code in the development and porting of the code as well as figure generation.

\vfill
\clearpage

\FloatBarrier
\vfill
\newpage

\section{End Matter\label{sec:end}}
\textit{Calculation Techniques:}
The typical approach used in dQMC is calculate e.g. the one particle addition spectrum, from correlators. This can also be done in pQMC. Here, the evolution stays at half filling, and in particular it is sign free. One inserts in a time window the correlator at slice $c_{t_1}$ and slice $c_{t_1}+\Delta$ for $\Delta=0\ldots c_{\text{max}}$. 
One would then perform $k$ runs over orbitals for both spins and obtain the correlators
\begin{subequations}
\begin{align}
G^+(\Delta)&=\sum_k\expval{c_k e^{-\Delta H}c^{\dagger}_k}\sim e^{-(E(N+1)-E(N)-U/2)\Delta}\,,\\
G^-(\Delta)&=\sum_k\expval{c^{\dagger}_k e^{-\Delta H}c_k}\sim e^{-(E(N-1)-E(N)-U/2)\Delta}\,,
\end{align}
\end{subequations}
with the creation and annihilation operators $c_k^{(\dagger)}$. The calculation of the charge gap and the addition and removal levels is then straight forward.

For the ground state charge we use results for the $\tau$-extrapolated energy difference
\begin{equation}
  \Delta E=\lim_{\tau\rightarrow\infty}E(N,\tau_i)-E(N-1,\tau_i)\,,
\end{equation}
between the $N$ and $N+1$ Hilbert spaces.
As we use the same configurations for each $N$-sector calculation, this difference is correlated and we exploit this fact to reduce uncertainties.  We obtain these energies using our multi-channel formalism.

In addition we present the staggered spin structure factor $S^{zz}_{\rm sdw}$, which measures antiferromagnetic correlations, and the charge-density-wave structure factor $S_{\rm cdw}$ defined as follows:
\begin{subequations}
\begin{align}
S^{zz}_{\rm sdw}&=\frac{1}{n_s}\expval{\Big(\sum_i \eta_i S^z_i\Big)^2}\,,\\
S_{\rm cdw}&=\frac{1}{n_s}\expval{\Big(\sum_i \eta_i \big(n_i-\expval{n_i}\big)\Big)^2}\,,
\end{align}
\end{subequations}
where $S^z_i$ denotes the $z$-component of the spin and $n_i$ the number of particles on site $i$. Hence for a singlet the full $S\cdot S$ structure factor is $\mathbf S_i\cdot\mathbf S_j$ is $3\,S^{zz}_{\rm sdw}$.  The sub-lattice signs $\eta_i$ we obtain from the hopping graph. These are the analogues of the axial $S_A$ and vector $S_V$ static structure factors of neutron matter~\cite{Ma:2023ahg}, respectively. This demonstrates
again the nice cross-fertilization of various fields. However since the nuclear force is attractive they behave exactly the other way  as in the condensed matter sytems considered here.

\begin{figure}[t]
 \centering
 \includegraphics[width=\linewidth]{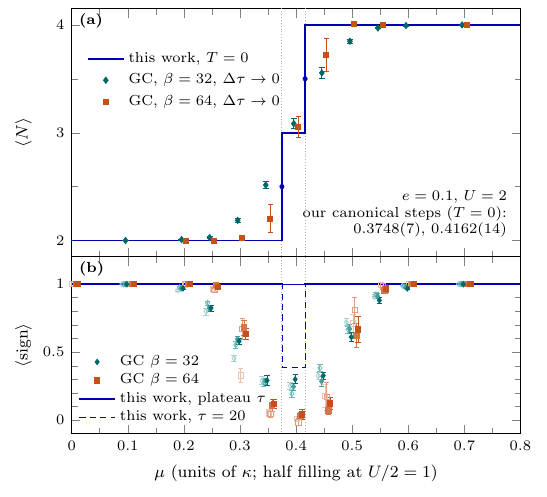}
 \caption{Ground-state charge for a 4-site toy model, for dQMC simulations at $\beta=32,64$ and our approach, together with the corresponding phase. The solid line represents the phase at which pQMC features a plateau. The dashed line $\tau=20$ illustrates that the sign problem is still present, however, the projection to such large times is not needed.}
 \label{fig:4ring}
\end{figure}

\textit{4-site ring:}
We illustrate in Fig.~\ref{fig:4ring} with a simple toy model ring the type of sign problem that is reduced by using pQMC. We choose a cyclobutadiene like structure, of 4 sites with $\kappa = 1$, and one bond with $\kappa=1.1$ employing the Hubbard model with $U=2$. 
This system is directly solvable for the charge of the ground state. However, due to the closeness of different orbitals, the orbital splitting is only $0.098$ and therefore simulations will feature a sign problem between in the critical region in which $N=3$ becomes the ground-state ($\mu=0.3745 - 0.4175$). A dQMC simulation would need to simulate $\beta\approx 135$ to achieve a visible step. The sign problem comes from the pair interacting around the ring which creates the close energy levels. However, since pQMC removes such states by symmetry, the needed projection time is roughly two orders of magnitude smaller and converges at $\tau\approx2$, hence the average phase stays close to $1$ for all practical purposes. Such ring structures are also present in e.g. perylene in terms of hexagons.

\textit{Trotterisation error:}
We discuss here the temporal discretization error for energies. For our effective Hamiltonian, we obtain the field averaged transfer matrix $M(a_t)=\exp{-a_t H_{\rm eff}}$ with $H_{\rm eff}=H+a_t^2 C +\mathcal{O}(a_t^4)$. Hence the wave function has a correction of the order $\mathcal{O}(a_t^2)$. Since we insert $H$ in the middle, see also Eq.~\eqref{eq:meas}, the bra as well as the ket converge to the same eigenvector $\Psi_0(a_t)=\Psi_0+a_t^2\phi$. We then obtain
\begin{equation}
 \expval{H}{\Psi_0(a_t)}=E_0+a_t^4\expval{H-E_0}{\phi}\,,
\end{equation}
where the cross terms proportional to $a_t^2$ vanish since \mbox{$(H-E_0)\Psi_0=0$}. Correlator errors still scale like $a_t^2$,
since they are eigenvalues of the transfer matrix.

\begin{figure}[t]
 \centering
 \includegraphics[width=\linewidth]{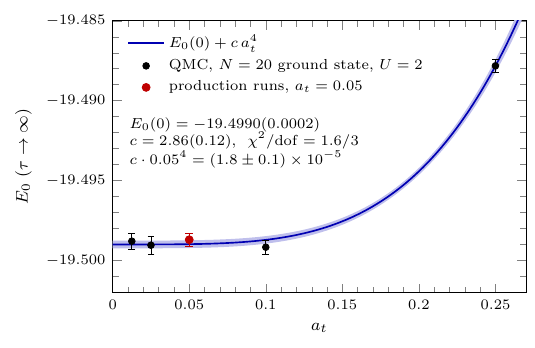}
 \caption{Energy of the perylene ground-state at half filling for $U=2$ as a function of $a_t$. The temporal lattice spacing for the production runs is indicated in red. This shows that the temporal discretization error indeed scales as $\mathcal{O}(a_t^4)$ for energies.}
 \label{fig:timestep}
\end{figure}

We show here in Fig.~\ref{fig:timestep} for the ground-state of Perylene at half filling that the energy scales indeed like $\mathcal{O}(a_t^4)$. We point out that for all practical purposes the temporal discretization uncertainty is below the statistical uncertainties and therefore no adjustment to $a_t\to 0$ is needed.

\begin{figure}
    \centering
    \includegraphics[width=\linewidth]{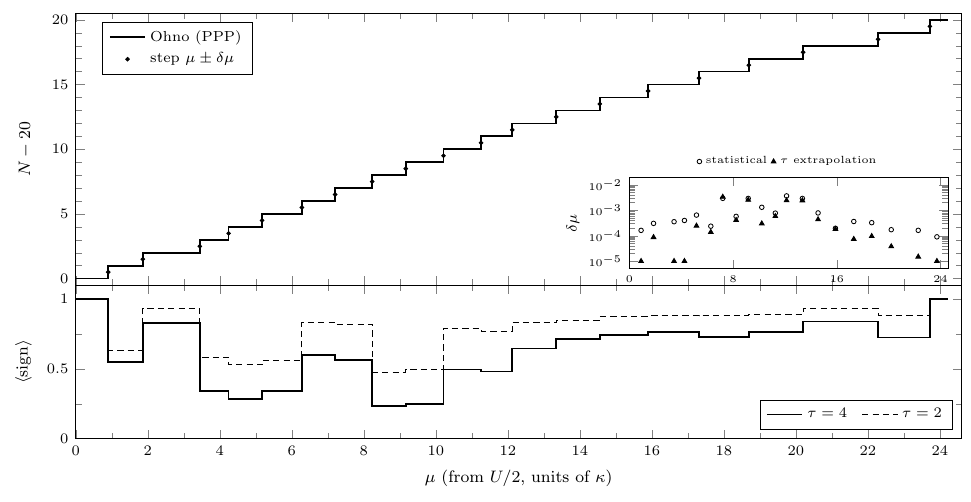}
    \caption{Ground-state charge for the PPP with the corresponding phase at selected $\tau$ The inset shows the uncertainty for the step size.}
    \label{fig:ohno-staircase}
\end{figure}

\textit{Perylene data:}
In Table~\ref{tab:perylene-spec} we show our results for the spectrum of perylene. Since the chemical potential is just an offset, the spectrum for arbitrary $\mu$ can be directly calculated. States within the same symmetry groups are calculated using the multi-channel approach. In addition we show also the result for the ground state charge together with the phase for the PPP in Fig.~\ref{fig:ohno-staircase}.
\begin{table}[htb]
\caption{Results for the neutral as well as one- and two-particle addition spectrum of perylene (in units of $\kappa$) and their associated parity and charge conjugation symmetry $(P,C)$.\label{tab:perylene-spec}}
\resizebox{\linewidth}{!}{
\begin{tabular}{@{}r cl cl cl@{}}

\toprule
 & \multicolumn{2}{c}{$U=2$} & \multicolumn{2}{c}{$U=3$} & \multicolumn{2}{c}{Ohno} \\
\cmidrule(l{4pt}r{4pt}){2-3}\cmidrule(l{4pt}r{4pt}){4-5}\cmidrule(l{4pt}r{4pt}){6-7}
$n$ & sym. & $E$ & sym. & $E$ & sym. & $E$ \\
\midrule
$E_0$ & ${}^{1}(+,+)$ & $-$19.4987(4) & ${}^{1}(+,+)$ & $-$16.1043(8) & ${}^{1}(+,+)$ & $-$20.85818(21) \\
\midrule

\multicolumn{7}{@{}l}{(a) neutral, $E_n(20)-E_0$} \\
\addlinespace[2pt]
1 & ${}^{1}(+,-)$ & 0.5361(16) & ${}^{1}(+,-)$ & 0.454(5) & ${}^{3}(+,-)$ & 0.6201(17) \\
2 & ${}^{1}(+,-)$ & 0.9347(7) & ${}^{3}(+,+)$ & 0.933(5) & ${}^{3}(-,-)$ & 1.2003(15) \\
3 & ${}^{3}(+,+)$ & 1.090(4) & ${}^{3}(-,-)$ & 0.948(4) & ${}^{3}(+,+)$ & 1.203(4) \\
4 & ${}^{3}(-,-)$ & 1.114(13) & ${}^{1}(+,+)$ & 1.052(11) & ${}^{1}(+,-)$ & 1.2096(9) \\
5 & ${}^{1}(+,+)$ & 1.1876(22) & ${}^{1}(-,+)$ & 1.078(6) & ${}^{1}(+,+)$ & 1.2984(12) \\
6 & ${}^{3}(-,+)$ & 1.2131(26) & ${}^{1}(-,-)$ & 1.101(6) & ${}^{1}(-,+)$ & 1.3360(28) \\
7 & ${}^{1}(-,+)$ & 1.2150(21) & ${}^{3}(-,+)$ & 1.132(9) & ${}^{1}(-,-)$ & 1.361(3) \\
8 & ${}^{3}(-,-)$ & 1.264(17) & ${}^{3}(-,-)$ & 1.172(7) & ${}^{3}(-,+)$ & 1.3731(27) \\
9 & ${}^{1}(-,-)$ & 1.272(14) & ${}^{1}(+,-)$ & 1.1781(15) & ${}^{3}(-,-)$ & 1.406(3) \\
10 & ${}^{1}(-,-)$ & 1.383(12) & ${}^{1}(-,-)$ & 1.382(6) & ${}^{1}(-,-)$ & 1.598(4) \\
11 & ${}^{1}(+,+)$ & 1.4422(21) & ${}^{1}(+,+)$ & 1.457(18) & ${}^{3}(-,+)$ & 1.6954(9) \\
12 & ${}^{3}(-,+)$ & 1.4442(9) & ${}^{3}(-,-)$ & 1.5919(18) & ${}^{3}(-,-)$ & 1.6959(11) \\
13 & ${}^{3}(-,-)$ & 1.445(8) & ${}^{3}(-,+)$ & 1.6196(24) & ${}^{1}(-,-)$ & 1.6980(12) \\
14 & ${}^{3}(+,+)$ & 1.4498(10) & ${}^{3}(+,+)$ & 1.6231(29) & ${}^{3}(-,-)$ & 1.7730(14) \\
15 & ${}^{1}(-,-)$ & 1.463(8) & ${}^{3}(-,-)$ & 1.6243(14) & ${}^{3}(+,+)$ & 1.8266(22) \\
16 & ${}^{1}(-,-)$ & 1.497(10) & ${}^{1}(-,-)$ & 1.6375(15) & ${}^{1}(+,+)$ & 1.858(3) \\
17 & ${}^{1}(-,+)$ & 1.5206(11) & ${}^{1}(-,+)$ & 1.7089(29) & ${}^{1}(-,-)$ & 1.9091(14) \\
18 & ${}^{1}(+,+)$ & 1.5876(17) & ${}^{1}(+,+)$ & 1.7823(28) & ${}^{1}(+,+)$ & 1.917(10) \\
19 & ${}^{1}(-,-)$ & 1.646(10) & ${}^{1}(-,-)$ & 1.8562(30) & ${}^{1}(-,+)$ & 1.9509(22) \\
\midrule
\multicolumn{7}{@{}l}{(b) $N+1$, $\varepsilon^{+}=E(21)-E_0-U/2$} \\
\addlinespace[2pt]
1 & ${}^{2}(-,+)$ & 0.3967(8) & ${}^{2}(-,+)$ & 0.4901(15) & ${}^{2}(-,+)$ & 0.90044(27) \\
2 & ${}^{2}(+,-)$ & 0.9927(16) & ${}^{2}(+,-)$ & 1.019(3) & ${}^{2}(+,-)$ & 1.5998(17) \\
3 & ${}^{2}(+,+)$ & 0.9963(13) & ${}^{2}(+,+)$ & 1.029(3) & ${}^{2}(-,-)$ & 1.612(6) \\
4 & ${}^{2}(-,-)$ & 1.0130(20) & ${}^{2}(-,-)$ & 1.059(4) & ${}^{2}(+,+)$ & 1.6154(20) \\
5 & ${}^{2}(+,+)$ & 1.0180(11) & ${}^{2}(+,+)$ & 1.063(3) & ${}^{2}(+,+)$ & 1.6414(11) \\
6 & ${}^{2}(-,+)$ & 1.492(5) & ${}^{2}(-,+)$ & 1.500(4) & ${}^{2}(-,+)$ & 2.11(5) \\
7 & ${}^{2}(+,-)$ & 1.569(3) & ${}^{2}(+,-)$ & 1.570(7) & ${}^{2}(+,-)$ & 2.237(7) \\
8 & ${}^{2}(-,-)$ & 1.814(5) & ${}^{2}(-,-)$ & 1.779(8) & ${}^{2}(-,-)$ & 2.498(6) \\
9 & ${}^{2}(+,+)$ & 2.071(7) & ${}^{2}(+,+)$ & 1.994(12) & ${}^{2}(+,+)$ & 2.761(9) \\
10 & ${}^{2}(+,-)$ & 2.414(11) & ${}^{2}(+,-)$ & 2.288(17) & ${}^{2}(+,-)$ & 3.138(12) \\
\midrule
\multicolumn{7}{@{}l}{(c) $N+2$, $E(22)-E_0-U$} \\
\addlinespace[2pt]
1 & ${}^{1}(+,+)$ & 0.9336(5) & ${}^{1}(+,+)$ & 1.1757(10) & ${}^{1}(+,+)$ & 2.7623(3) \\
2 & ${}^{3}(-,+)$ & 1.4294(10) & ${}^{3}(-,+)$ & 1.5915(18) & ${}^{3}(+,-)$ & 3.3385(6) \\
3 & ${}^{3}(-,-)$ & 1.4439(7) & ${}^{3}(-,-)$ & 1.6176(22) & ${}^{3}(-,+)$ & 3.3625(12) \\
4 & ${}^{1}(-,+)$ & 1.4479(7) & ${}^{3}(-,+)$ & 1.6238(19) & ${}^{3}(-,-)$ & 3.4006(24) \\
5 & ${}^{3}(+,-)$ & 1.4485(7) & ${}^{3}(+,-)$ & 1.6259(17) & ${}^{3}(-,+)$ & 3.4371(19) \\
6 & ${}^{1}(-,+)$ & 1.4775(12) & ${}^{1}(-,+)$ & 1.6373(20) & ${}^{1}(-,+)$ & 3.4639(18) \\
7 & ${}^{1}(-,-)$ & 1.5201(8) & ${}^{1}(-,-)$ & 1.7071(24) & ${}^{1}(-,-)$ & 3.4769(22) \\
8 & ${}^{1}(+,-)$ & 1.5889(12) & ${}^{1}(+,-)$ & 1.7893(29) & ${}^{1}(+,-)$ & 3.6642(19) \\
9 & ${}^{1}(-,+)$ & 1.6257(14) & ${}^{1}(-,+)$ & 1.855(4) & ${}^{1}(-,+)$ & 3.6770(28) \\
\bottomrule
\end{tabular}
}
\end{table}
\clearpage

\bibliographystyle{unsrturl}

\bibliography{reference}

\end{document}